\documentclass[12pt]{article}
\usepackage[utf8]{inputenc}
\usepackage[english]{babel}
\usepackage{amsmath,amssymb,amsthm,mathtools}
\usepackage{graphicx,multirow,booktabs,array}
\usepackage{authblk,caption}
\usepackage{algorithm,algpseudocode}
\usepackage{microtype}
\usepackage{natbib}
\usepackage[colorlinks=true,linkcolor=red,citecolor=blue,urlcolor=blue]{hyperref}
\hypersetup{pdftitle={Estimating optimal cluster-wide treatment rules},pdfauthor={Jiaqi Tong and Fan Li}}
\newcommand{\spacingset}[1]{\renewcommand{\baselinestretch}{#1}\small\normalsize}
\allowdisplaybreaks

\newtheorem{assumption}{Assumption}
\newtheorem{remark}{Remark}
\newtheorem{theorem}{Theorem}
\newtheorem{proposition}{Proposition}

\newcommand{\calA}{\mathcal A}
\newcommand{\calC}{\mathcal C}
\newcommand{\calD}{\mathcal D}
\newcommand{\calH}{\mathcal H}
\newcommand{\bbE}{\mathbb E}
\newcommand{\one}{\mathbb I}
\newcommand{\bY}{\boldsymbol Y}
\newcommand{\bX}{\boldsymbol X}
\newcommand{\bH}{\boldsymbol H}
\newcommand{\sgn}{\operatorname{sign}}
\newcommand{\argmax}{\operatorname*{arg\,max}}
\newcommand{\ind}{\one}
\newcommand{\mR}{\mathrm R}
\newcommand{\mE}{\mathrm E}

\newcommand{\suppref}[1]{\hyperlink{supplement}{#1}}

\begin{document}
\spacingset{1}
\title{\Large\bfseries Estimating optimal cluster-wide treatment rules}
\author{
  Jiaqi Tong$^{1}$ and Fan Li$^{1,*}$\vspace{0.2cm}\\
  $^{1}$Department of Biostatistics, Yale School of Public Health,\\
  New Haven, CT, USA\\
  $^{*}$\emph{email}: fan.f.li@yale.edu
}
\date{December 14, 2026}
\maketitle

\bigskip
\begin{abstract}
Cluster-wide interventions require a common treatment even when effects differ across members. We develop a nonparametric framework for learning optimal cluster-wide treatment rules (CWTRs) in cluster randomized trials and clustered observational studies, allowing informative cluster size, heterogeneous member effects, and arbitrary within-cluster dependence. We show that all nonnegative baseline value weights share an unrestricted optimal CWTR determined by the sign of the cluster-average conditional treatment effect. We propose three learners combining cross-fitted nuisance estimation with direct rule optimization: inverse probability weighting, augmented inverse probability weighting, and orthogonal double residual learning. The latter two reduce sensitivity to nuisance estimation errors, while double residualization further avoids inverse propensity weighting, a potential source of instability under limited overlap. We establish nonasymptotic regret bounds for linear and decision tree rules and surrogate relaxations using support vector machines and neural networks. Simulations show competitive performance in linear settings and substantially lower regret than existing clustered Q-learning in nonlinear settings, including those with opposing member effects. An educational experiment in Mexican high schools illustrates our proposed methods, which are implemented in the R~package~\texttt{CWTR}.
\end{abstract}

{\raggedright\noindent\textit{Keywords:} Causal inference; cluster randomized trials; clustered observational studies; \mbox{cost-sensitive classification}; optimal cluster-wide treatment rules; orthogonal~statistical~learning.\par}

\medskip
\noindent\hypertarget{supplement}{\textit{Supplementary material}}\quad\url{https://deckardt98.github.io/}
\vfill
\newpage
\spacingset{1.8}
\clubpenalty=10000
\widowpenalty=10000

\section{Introduction}\label{sec:introduction}

A clinic considering a system-level intervention or a school considering a new educational program must choose a treatment for the cluster as a whole. When treatment benefits vary across clusters, the average treatment effect alone is insufficient to determine which clusters should receive the intervention to maximize population benefits. Within a cluster, the same treatment may benefit some members and harm others, creating a tension between optimal individual treatment recommendations and the optimal cluster-level recommendation. A \emph{cluster-wide treatment rule} (CWTR) uses baseline information about a cluster and its members to recommend the optimal treatment for all members in that cluster. The resulting decision problem is to aggregate member outcomes into a population value function and learn an optimal CWTR that maximizes this value.

Learning CWTRs is a natural objective in cluster randomized trials (CRTs) \citep{DonnerKlar2000} and \emph{clustered observational studies} (COSs) \citep{keele2017optimal,austin2026using}. CRTs randomize intact clusters, whereas COSs observe clusters receiving a common treatment through an observational assignment mechanism. In these studies, cluster-level treatment assignment is necessary because of logistical, political, or administrative constraints, or because the intervention itself operates at the cluster level. The common treatment decision can nevertheless draw on the full baseline profile of a cluster and its members, allowing member-level characteristics to guide optimal cluster-level treatment selection. To evaluate a CWTR, it is required to first aggregate member outcomes within each cluster. Assigning each cluster equal weight yields the cluster-average value, whereas assigning each individual equal weight regardless of cluster membership yields the individual-average value. These two values can differ substantially when cluster size is informative, as when treatment effects differ between larger and smaller clusters \citep{kahan2023estimands}.

A substantial literature has emerged on optimal individualized treatment rules (ITRs), which use an individual's baseline characteristics to guide optimal treatment selection for that individual. Indirect methods base the choice on a fitted outcome regression or treatment contrast \citep{murphy2005generalization,qian2011performance,schulte2015q,mo2022efficient}, whereas direct methods compare candidate rules by their estimated value \citep{zhao2012estimating,zhou2017residual,zhao2019efficient,athey2021policy,zhou2023offline}. In clustered settings with individual-level assignment, \citet{zhangimai2023clustered} account for interference while allowing treatment to be tailored to each member. When member-specific conditional average treatment effects differ in sign within a cluster, the individually optimal recommendations favor different treatments. These recommendations cannot be implemented simultaneously when treatment must be assigned to the cluster as a whole. For example, in the Mexican high school experiment analyzed in Section~\ref{sec:application}, schools were randomly assigned to an educational information program or to a control group \citep{Avitabile2018}. We ask which schools should receive the program, given their baseline characteristics, to increase student participation in the final-year examination. The program could raise a school's expected participation rate even if it made most students slightly less likely to take the examination, provided the gains for the remaining students outweighed those losses. The same decision arises in other studies where individual assignment is infeasible or impractical and one treatment must be chosen for a cluster whose members may respond differently.

To date, fewer studies have addressed how to learn a CWTR when treatment effects vary within and across clusters. In CRTs, \citet{li2026clusterCATE} considered an extensive simulation to evaluate methods for estimating member-specific conditional average treatment effects. \citet{song2026csmart} used clustered $Q$-learning to estimate dynamic treatment regimens in trials that sequentially randomize treatment at the cluster level. Their working model assumed a homogeneous treatment contrast within each cluster, so the same treatment becomes optimal for every member under the model. Together, these studies leave underexplored the problem of learning an optimal CWTR in the general, nonparametric setting. In particular, when a common intervention benefits some members but harms others, how can we learn a CWTR that maximizes value in the target population?

\subsection{Our contributions}
In this article, we develop a nonparametric framework for learning CWTRs in CRTs and COSs when conditional average treatment effects can vary in magnitude and sign both across clusters and among members of the same cluster. Our specific contributions are fourfold. First, to balance gains and losses across members, we seek a CWTR that maximizes a weighted average of the within-cluster mean potential outcomes under the rule \citep{li2025model}. Although the weights can change a rule's population value, we prove a key result that the same unrestricted CWTR is optimal for all nonnegative value weights, hence providing a common basis for computing the optimal CWTR across a class of population value functions in this context. Second, we develop three flexible methods for learning an optimal CWTR. The first extends outcome weighted learning \citep{zhao2012estimating} to cluster-wide decisions using inverse probability weighting (IPW). The other two reduce sensitivity to nuisance estimation errors through orthogonal statistical learning. One uses augmented IPW (AIPW), and the other extends the orthogonal double residual learning (ODRL) approach of \citet{tong2026orthogonal}. Third, we derive nonasymptotic bounds on regret, the loss in population value from using a learned CWTR in place of an optimal one. The bounds separate the contributions of approximation, sampling, optimization, and nuisance estimation errors. Fourth, for practical implementation, we further use surrogate relaxations to simplify computation over flexible rule classes and derive regret bounds for the resulting rules. We then report on simulations to demonstrate substantial reductions in population value regret and treatment misclassification for the proposed flexible learners relative to the existing clustered $Q$-learning \citep{song2026csmart} in nonlinear settings. The gains are the most substantial in the setting where member-specific CATEs differ in sign within clusters.

The remainder of this article is organized as follows. Section~\ref{sec:setup} defines the value targets and their common optimal CWTR. Sections~\ref{sec:ipw-learner}--\ref{sec:implementation} develop and implement the three learners. Section~\ref{sec:population} establishes Fisher consistency and double robustness for AIPW and ODRL and compares score variability in CRTs. Section~\ref{sec:binary-sieves} establishes general bounds on the value regret of rules learned by direct optimization or by minimizing a surrogate loss. Sections~\ref{sec:simulations} and~\ref{sec:application} present the simulations and the Mexican high school application. Section~\ref{sec:conclusion} concludes.

\section[Notation, assumptions, and cluster-wide treatment rules]{Notation, assumptions, and\\cluster-wide treatment rules}\label{sec:setup}

We consider a two-arm CRT or COS with $M$ clusters. For each cluster $i\in[M]$, let $N_i$ denote its size, with $2\leq N_i\leq\bar N<\infty$, and let $\boldsymbol C_i\in\calC\subseteq\mathbb R^{d_c}$ denote its cluster-level baseline covariates, where $[n]=\{1,\ldots,n\}$ for any positive integer $n$. We collect the member-level covariates in $\bX_i=(\boldsymbol X_{i1},\ldots,\boldsymbol X_{iN_i})^\top\in\mathcal X_{N_i}\subseteq\mathbb R^{N_i\times d_x}$, whose row $\boldsymbol X_{ij}$ contains member $j$'s $d_x$ covariates. The full baseline profile of cluster $i$ is $\bH_i=(N_i,\boldsymbol C_i,\bX_i)\in\calH$, where $\calH=\bigcup_{n=2}^{\bar N}\bigl(\{n\}\times\calC\times\mathcal X_n\bigr)$ accommodates profiles of different dimensions as cluster size varies. Let $A_i\in\calA:=\{-1,1\}$ denote the potential treatment received by cluster $i$. Under treatment $a$, write its potential outcome vector as $\bY_i(a)=\{Y_{i1}(a),\ldots,Y_{iN_i}(a)\}^\top\in\mathbb R^{N_i}$. We assume that cluster membership and size are determined before treatment assignment. Under the cluster-level Stable Unit Treatment Value Assumption, there is no interference between clusters, and the observed outcome vector satisfies $\bY_i=\bY_i(A_i)$. We denote its within-cluster mean by $\overline Y_i=N_i^{-1}\sum_{j=1}^{N_i}Y_{ij}$ and interpret outcomes as rewards, with larger values preferred without loss of generality. Then the observed data for cluster $i$ is $O_i=(\bY_i,A_i,\bH_i)$.

We represent a CWTR by a measurable rule $d:\calH\to\calA$ that recommends one treatment for the cluster. Under a given rule $d$, the within-cluster mean potential outcome is $\overline Y\{d(\bH)\}=N^{-1}\sum_{j=1}^N Y_j\{d(\bH)\}$. Multiplying this mean by a prespecified nonnegative baseline weight gives the \emph{weighted cluster reward}. Following \citet{li2025model}, we define the \emph{value function} for a rule as the normalized population expectation of that reward
\begin{equation*}
V_q(d)=\nu_q^{-1}\bbE\left[w_q(\bH)\overline Y\{d(\bH)\}\right],
\end{equation*}
where the weight $w_q:\calH\to[0,\infty)$ is prespecified and satisfies $0<\nu_q:=\bbE\{w_q(\bH)\}<\infty$. The weight may depend on $N$, $\boldsymbol C$, or summaries of the member-level baseline covariates. As two typical choices, the constant weight $w_C(\bH)=1$ and the cluster size weight $w_I(\bH)=N$ give equal weight to clusters and members, respectively, defining the cluster-average and individual-average values \citep{kahan2023estimands,li2025model}. Furthermore, an indicator weight can also target a cluster subgroup; multiplying it by $N$ gives the individual-average counterpart. Supplementary Table~\suppref{S1} provides the definition of these values. To identify these values and find their optimum over all measurable rules $\calD$, we impose two assumptions.

\begin{assumption}[Independent clusters]\label{assump:superpopulation}
The complete cluster data $W_i=\{N_i,\allowbreak \boldsymbol C_i,\allowbreak \bX_i,\allowbreak \bY_i(1),\allowbreak \bY_i(-1)\}$, $i\in[M]$, are independent and identically distributed. For each treatment $a\in\calA$, we assume $\bbE\{\sum_{j=1}^{N_i}Y_{ij}(a)^2\}<\infty$.
\end{assumption}

Assumption~\ref{assump:superpopulation} treats clusters as independent draws from a common superpopulation while allowing arbitrary dependence among members within each cluster. It accommodates informative cluster size, in the sense that $N_i$ may be associated with other baseline covariates, potential outcomes, and treatment effects. It also allows treatment effects to vary both across and within clusters; in particular, members of the same cluster may have conditional average treatment effects of opposite signs.

\begin{assumption}[Conditional exchangeability and positivity]\label{assump:causal}
Let $\pi_1(\bH)=\Pr(A=1\mid\bH)$ denote the cluster propensity score and write $\pi_{-1}=1-\pi_1$. For each cluster, (i) $A\perp\{\bY(1),\bY(-1)\}\mid\bH$; and (ii) $\epsilon_M\leq\pi_1(\bH)\leq1-\epsilon_M$ almost surely for some $\epsilon_M\in(0,1/2]$, which may remain constant or converge slowly to $0$ as $M\to\infty$.
\end{assumption}

Conditional exchangeability rules out unmeasured confounding. It follows from randomization in a CRT when $\bH$ includes the design variables and requires sufficient adjustment for confounding in a COS. Positivity ensures that both treatments have positive probability conditional on $\bH$, while allowing $\epsilon_M$ to decrease accommodates weakening overlap as the number of clusters grows.

Under our setup, the cluster-level treatment must balance benefits and harms across members. Let $\boldsymbol\mu_a(\bH)=\bbE(\bY\mid A=a,\bH)$ and $\boldsymbol\tau=\boldsymbol\mu_1-\boldsymbol\mu_{-1}$ denote the vectors of conditional outcome means and member-specific treatment effects. Their cluster averages are given by $\overline\mu_a=N^{-1}\boldsymbol1_N^\top\boldsymbol\mu_a$ and $\overline\tau=\overline\mu_1-\overline\mu_{-1}$, where $\boldsymbol1_N$ is the vector of ones. This \emph{cluster-average conditional average treatment effect (c-CATE)}, $\overline\tau(\bH)$, measures the net benefit of treating the cluster. The following result identifies the value function, characterizes an optimal CWTR across all nonnegative value weights, and provides an exact expression for value regret.

\begin{theorem}[Common optimal rule]\label{prop:value-identification}
Under Assumptions~\ref{assump:superpopulation}--\ref{assump:causal}, the value function for any measurable CWTR $d$ is identified by
\begin{align*}
V_q(d)
=\nu_q^{-1}\bbE\left[w_q(\bH)\overline\mu_{d(\bH)}(\bH)\right]= \nu_q^{-1}\bbE\left[
\frac{w_q(\bH)\overline Y\,\ind\{A=d(\bH)\}}{\pi_A(\bH)}
\right],
\end{align*}
where $\nu_q=\bbE\{w_q(\bH)\}$ is the normalizing constant, $\overline\mu_{d(\bH)}(\bH)$ is the conditional mean of the cluster-average outcome, $\overline\mu_a(\bH)=\bbE(\overline Y\mid A=a,\bH)$, evaluated at $a=d(\bH)$, and $\pi_A(\bH)=\pi_1(\bH)\ind\{A=1\}+\pi_{-1}(\bH)\ind\{A=-1\}$ is the probability of the observed treatment given $\bH$, with $\ind(\cdot)$ denoting the indicator function. A common unrestricted optimizer for every possible $w_q$ is
\[
d^\ast(\bH)=\sgn\{\overline\tau(\bH)\},
\]
where $\overline\tau(\bH)=\overline\mu_1(\bH)-\overline\mu_{-1}(\bH)$ is the c-CATE and $d^\ast\in\argmax_{d\in\calD}V_q(d)$, with $\calD$ denoting the class of all measurable rules. Its value regret is
\[
V_q(d^\ast)-V_q(d)
=
\nu_q^{-1}\bbE\left[
w_q(\bH)|\overline\tau(\bH)|
\ind\{d(\bH)\ne d^\ast(\bH)\}
\right],
\]
where $\sgn(x)=\ind(x\geq0)-\ind(x<0)$. A rule is optimal under weight $w_q$ if and only if it agrees with $d^\ast$ almost surely on $\{w_q(\bH)>0,\ \overline\tau(\bH)\ne0\}$.
\end{theorem}

An immediate insight from Theorem \ref{prop:value-identification} is that all nonnegative baseline weights share $d^\ast$ as an unrestricted optimal CWTR. The weights can nevertheless change both value and value regret. The value function weights the expected outcome at each baseline profile; regret uses the same weights to average the benefit lost when a rule selects a less beneficial treatment. Following \citet{kitagawa2018should}, we call $d^\ast$ an \emph{unrestricted optimal rule}. The same value formulation applies to a restricted class $\calD'\subset\calD$, where a restricted optimal CWTR maximizes value over $\calD'$. Under informative cluster size, this optimum may depend on the chosen value weight (Supplementary Sections~\suppref{S2.3} and \suppref{S2.4}). We focus on the unrestricted optimum $d^\ast$ in the remainder of the manuscript, leaving a systematic study of how value weights affect restricted optima to future research.

\begin{remark}[Opposing member effects and common decisions]\label{remark:difference-opposing}

Under the working linear mixed-effects model of \citet{song2026csmart}, all members of a cluster share the same treatment contrast, so one treatment maximizes every member's expected outcome. When member-specific effects have opposite signs at a baseline profile $\bH$, no common treatment maximizes every member's expected outcome. Because the intervention is delivered to the cluster as a whole, the largest attainable expected cluster-average outcome satisfies $\max_{a\in\calA} N^{-1}\sum_{j=1}^N\mu_{a,j}(\bH) < N^{-1}\sum_{j=1}^N\max_{a\in\calA}\mu_{a,j}(\bH)$, where $\mu_{a,j}(\bH)$ is the expected outcome for member $j$ under treatment $a$ at that profile. For example, suppose a cluster has three members with treatment effects $(4,-1,-1)^\top$. Relative to assigning treatment $-1$ to all three, the average of the member-specific maxima gives a gain of $4/3$, which is unattainable under a common treatment. The optimal feasible decision assigns treatment $1$ to all three and yields a gain of $(4-1-1)/3=2/3$.
\end{remark}

\section[Learning optimal CWTRs by inverse probability weighting]{Learning optimal CWTRs by\\inverse probability weighting}\label{sec:ipw-learner}

Theorem~\ref{prop:value-identification} suggests learning a CWTR by directly maximizing an IPW estimate of value, extending the outcome weighted learning approach of \citet{zhao2012estimating} to cluster-wide treatment decisions. For each treatment $a\in\calA$ and cluster $i\in[M]$, let $\widehat p_{a,i}$ denote the known or estimated probability that cluster $i$ receives treatment $a$ given its baseline profile $\bH_i$. In a CRT, set $\widehat p_{a,i}=\pi_a(\bH_i)$ using the assignment probability specified by the design. In a COS, fit a binary regression model (e.g., logistic regression) for treatment assignment using one observation per cluster, with predictors chosen based on subject-matter knowledge from cluster-level baseline covariates and summaries of member-level baseline covariates such as within-cluster means or medians. Write $\widehat p_{a,i}=\widehat p_a^{(-i)}(\bH_i)$ for the prediction from a model fitted without cluster $i$. Section~\ref{sec:implementation} describes how to obtain these predictions by cross-fitting. Let $\calD_M$ be a nonempty class of candidate rules. For each $d\in\calD_M$, we estimate its value by
\begin{equation}\label{eq:ipw-value-learner}
\widehat V_q^{\mathrm{IPW}}(d)=
\frac{\sum_{i=1}^M w_q(\bH_i)\overline Y_i\ind\{A_i=d(\bH_i)\}/\widehat p_{A_i,i}}
{\sum_{i=1}^M w_q(\bH_i)},
\end{equation}
where the indicator selects clusters whose observed treatment matches the rule's recommendation. The IPW learner selects a rule in $\calD_M$ that maximizes \eqref{eq:ipw-value-learner}. Section~\ref{sec:implementation} describes how to fit this rule by weighted classification. The weight $w_q$ determines the value function. By Theorem~\ref{prop:value-identification}, an unrestricted optimal CWTR under a different nonnegative weight is also optimal for $V_q$, provided the alternative weight is positive wherever $w_q>0$. Thus, consistent learning of this rule does not require correctly specifying the value weights.

Despite its simplicity, the IPW construction leaves three opportunities to improve learning. First, its regret bound generally includes a term linear in the propensity estimation error, so misspecification can prevent consistency and slow propensity estimation can limit convergence. Second, known assignment probabilities remove this term, but the precision of rule comparisons still depends on how much the weighted outcomes vary across clusters (Proposition~\ref{prop:score-bridge} and Supplementary Section~\suppref{S5.15}). Third, adding a constant to every outcome can change the empirical IPW rule, even though it leaves the optimal CWTR unchanged. These features motivate using outcome predictions to enhance IPW learning. The next section develops two orthogonal learners for which outcome adjustment reduces sensitivity to nuisance estimation error, can lower score variability, and preserves the learned rule when outcomes and fitted predictions shift by the same constant.

\section{Two orthogonal direct learners}\label{sec:two-learners}
We incorporate outcome predictions in two ways. AIPW \citep{zhao2019efficient,athey2021policy} augments the IPW value estimator with arm-specific outcome regressions; ODRL \citep{tong2026orthogonal} multiplies treatment and outcome residuals given the baseline profile. We index these learners by $\mE$ and $\mR$, respectively.

\subsection{Efficient value estimation and AIPW learning}\label{sec:eif-learner}
The AIPW learner uses a nonparametrically efficient and doubly robust estimator of the value under a fixed CWTR. Write $\pi=\pi_1$ and $\mu_{a,0}=\overline\mu_a$ for the true treatment probability and arm-specific outcome means. Let $\eta_{\mE}=(p,\mu_1,\mu_{-1})$ collect candidate functions $p:\calH\to(0,1)$ and $\mu_a:\calH\to\mathbb R$, with $p_1=p$ and $p_{-1}=1-p$. For each $a\in\calA$, define the augmented response $D_a(O;\eta_{\mE})=\mu_a(\bH)+ \frac{\ind(A=a)}{p_a(\bH)}\{\overline Y-\mu_a(\bH)\}$. Write $\Gamma_{\eta_{\mE}}=D_1-D_{-1}$ for the augmented treatment contrast and $\eta_{\mE,0}=(\pi,\mu_{1,0},\mu_{-1,0})$ for the true nuisance functions. The next result uses these augmentations to characterize efficient estimation of a fixed rule's value.

\begin{proposition}[Efficient influence function]\label{prop:eif-value}
Fix a measurable rule $d$ and a prespecified weight $w_q$. The efficient influence function of $V_q(d)$ in the nonparametric model is
\begin{equation*}
\varphi_{q,d}(O)=\frac{w_q(\bH)}{\nu_q}
\{D_{d(\bH)}(O;\eta_{\mE,0})-V_q(d)\}.
\end{equation*}
It is also the efficient influence function when the assignment probabilities are known.
\end{proposition}

The efficient influence function (EIF) has a form similar to those in \citet{wang2024modelrobust} and \citet{li2025model} for estimating causal effects in CRTs, motivating a nonparametrically efficient estimator for the value obtained by setting its empirical mean to zero. The weight function $w_q$ is treated as known; weights that depend on the unknown data distribution are considered in Supplementary Section~\suppref{S3.1}.

Based on the EIF, we construct a debiased machine learning (DML) estimator \citep{dml} of the value under a fixed rule. To proceed, partition the clusters into $R$ folds of approximately equal size, and let $r(i)\in[R]$ denote the fold containing cluster $i$. Write $\widehat\eta_{\mE}^{(-r)}=(\widehat p^{(-r)},\widehat\mu_1^{(-r)},\widehat\mu_{-1}^{(-r)})$ for nuisance estimates trained outside fold $r$. For each $a\in\calA$, we fit $\widehat\mu_a^{(-r)}$ by regressing the cluster-average outcome $\overline Y$ on baseline covariates among training clusters that received treatment $a$. These regressions can use parametric models or an ensemble method such as Super Learner \citep{vanderlaan2007super}, which uses cross-validation to combine predictions from candidate nonparametric models such as neural networks and spline smoothers. The DML estimator is
\begin{equation}\label{eq:eif-value-estimator}
\widehat V_q^{\mE}(d)=
\frac{\sum_{i=1}^M w_q(\bH_i)
D_{d(\bH_i)}\{O_i;\widehat\eta_{\mE}^{(-r(i))}\}}
{\sum_{i=1}^M w_q(\bH_i)}.
\end{equation}
Supplementary Theorem~\suppref{S1} proves the asymptotic linearity and discusses variance estimation for the DML estimator. That is, for a fixed rule or a rule estimated on an independent sample, the DML estimator is $\sqrt{M}$-consistent, asymptotically normal, and nonparametrically efficient under the standard conditions that the nuisance estimators converge faster than $M^{-1/4}$ in a COS or that the outcome regression estimator is consistent in a CRT. Finally, to learn the optimal CWTR efficiently, we maximize the DML value estimator in \eqref{eq:eif-value-estimator} over $d\in\calD_M$. We refer to the resulting procedure as AIPW learning.

\subsection{Vector Robinson residualization and ODRL learning}\label{sec:vector-robinson}

AIPW learning incorporates outcome predictions to reduce nuisance sensitivity and score variability, but its empirical score remains sensitive to large inverse propensity weights when overlap is poor. We develop an alternative based on treatment and outcome residuals by extending the ODRL method of \citet{tong2026orthogonal} to the clustered setting. Let $e_0(\bH)=2\pi(\bH)-1=\bbE(A\mid\bH)$ denote the conditional treatment mean and $\boldsymbol m_0(\bH)=\bbE(\bY\mid\bH)$ the conditional outcome mean vector. The following proposition extends Robinson's decomposition \citep{robinson1988root} to member-specific effects and provides a least squares criterion for estimating the CATE vector.

\begin{proposition}[Vector residualization]\label{prop:vector-robinson}
Under Assumption~\ref{assump:causal},
\[
\bY-\boldsymbol m_0(\bH)=
\frac{A-e_0(\bH)}{2}\boldsymbol\tau(\bH)+\boldsymbol\xi,
\]
where $\boldsymbol\xi\in\mathbb R^N$ satisfies $\bbE(\boldsymbol\xi\mid A,\bH)=\boldsymbol0_N$. Write $\|\cdot\|_2$ for the Euclidean norm. For a value weight satisfying $\bbE[w_q(\bH)N^{-1}\sum_{a\in\calA}\|\bY(a)\|_2^2]<\infty$ and a measurable candidate CATE vector $\boldsymbol f(\bH)\in\mathbb R^N$, define
\[
J_q(\boldsymbol f)=
\bbE\left[
\frac{w_q(\bH)}{N}
\left\|
\bY-\boldsymbol m_0-\frac{A-e_0}{2}\boldsymbol f(\bH)
\right\|_2^2
\right].
\]
Among all measurable vector functions with finite $J_q(\boldsymbol f)$, $\boldsymbol\tau$ minimizes this criterion. Every other minimizer agrees with $\boldsymbol\tau$ wherever $w_q(\bH)>0$, except on a set of probability zero. Moreover,
\begin{equation}\label{eq:robinson-excess}
J_q(\boldsymbol f)-J_q(\boldsymbol\tau)=
\bbE\left[
\frac{w_q(\bH)\pi(1-\pi)}{N}
\|\boldsymbol f-\boldsymbol\tau\|_2^2
\right].
\end{equation}
\end{proposition}

Several remarks are in order. First, residualizing treatment and outcomes with respect to $\bH$ yields a regression representation in which the coefficient of $(A-e_0)/2$ is the CATE vector $\boldsymbol\tau$. The conditional mean-zero property of $\boldsymbol\xi$ makes $\boldsymbol\tau$ the minimizer of $J_q$, providing a least squares criterion for estimating the member-specific treatment effects. Second, \eqref{eq:robinson-excess} expresses the excess risk as an overlap weighted mean squared error across cluster members, emphasizing profiles where both treatments are well represented \citep{li2018balancing}.

To derive a criterion for a common treatment decision, substitute $\boldsymbol f(\bH)=d(\bH)\boldsymbol1_N$ into $J_q$. After expanding the squared norm and using $d(\bH)^2=1$, only the cross term depends on $d$. Minimizing $J_q(d\boldsymbol1_N)$ over $d$ is therefore equivalent to maximizing
\begin{equation}\label{eq:odrl-rule-criterion}
\bbE\!\left[w_q(\bH)d(\bH)\{A-e_0(\bH)\}\{\overline Y-m_0(\bH)\}\right],
\end{equation}
where $m_0(\bH)=\bbE(\overline Y\mid\bH)$. To see why \eqref{eq:odrl-rule-criterion} targets an optimal CWTR, note that the product of the treatment and outcome residuals has conditional mean $2\pi(\bH)\{1-\pi(\bH)\}\overline\tau(\bH)$ given $\bH$. Under positivity, this mean has the same sign as $\overline\tau(\bH)$. Thus, $d^\ast(\bH)=\sgn\{\overline\tau(\bH)\}$ maximizes the criterion even when treatment effects have opposite signs across members. We refer to this procedure as ODRL, in which we maximize the empirical version of \eqref{eq:odrl-rule-criterion} over $d\in\calD_M$ using cross-fitted treatment and outcome residuals.

Furthermore, Supplementary Section~\suppref{S3.3} extends Proposition~\ref{prop:vector-robinson} to generalized least squares and characterizes when covariance weighting preserves the optimal CWTR. Modeling within-cluster dependence may improve estimation precision, but we leave a formal assessment of this possibility to future research. Finally, to provide an EIF interpretation of ODRL, we show in Supplementary Section~\suppref{S5.4} that, when treatment assignment probabilities are unknown, the centered weighted residual product is the EIF for the unnormalized overlap weighted average treatment effect.

\section{Implementation using weighted classification}\label{sec:implementation}

IPW and AIPW learn a CWTR by maximizing estimated rule value, while ODRL maximizes an empirical criterion based on treatment and outcome residuals. To fit these rules using existing R software for ITR learning, such as \texttt{rpart} for trees or \texttt{WeightSVM} for support vector machines, we express all three objectives as weighted classification problems. Each cluster contributes a scalar score $z$ based on its average outcome, while cluster size, cluster-level covariates, and summaries of individual-level covariates serve as predictors. With $\sgn(z)$ as the label and $|z|$ as the weight, the classification loss for a treatment rule $d\in\{-1,1\}$ is
\begin{equation}\label{eq:direct-loss}
\ell(z,d)=|z|\ind\{d\ne\sgn(z)\}=\frac{|z|-zd}{2}.
\end{equation}
Writing $z_i$ for the score of cluster $i$, we fit a CWTR by minimizing the average misclassification cost $M^{-1}\sum_{i=1}^M\ell\{z_i,d(\bH_i)\}$ over $d\in\calD_M$.

The three learners differ in how they construct the cluster score. IPW uses $\widehat Z_{q,i}^{\mathrm{IPW}}=w_q(\bH_i)A_i\overline Y_i/\widehat p_{A_i,i}$, where $\widehat p_{A_i,i}$ is the known or fitted probability of the observed treatment. AIPW uses the augmented treatment contrast from Section~\ref{sec:eif-learner},
\begin{equation}\label{eq:aipw-score}
Z_q^{\mE}(O;\eta_{\mE})=w_q(\bH)\{D_1(O;\eta_{\mE})-D_{-1}(O;\eta_{\mE})\}.
\end{equation}
For these two scores, minimizing the empirical classification loss maximizes the corresponding estimated value, since $\ind(A=d)=(1+Ad)/2$ and $D_d=(D_1+D_{-1})/2+d(D_1-D_{-1})/2$, respectively. ODRL uses the weighted residual product
\begin{equation}\label{eq:odrl-score}
Z_q^{\mR}(O;\eta_{\mR})=w_q(\bH)\{A-e(\bH)\}\{\overline Y-m(\bH)\},
\end{equation}
where $\eta_{\mR}=(e,m)$ has true value $\eta_{\mR,0}=(e_0,m_0)$. With this score, minimizing the empirical classification loss maximizes the empirical version of \eqref{eq:odrl-rule-criterion}. Algorithm~\ref{alg:cross-fitted-cwtr} describes how to compute the cross-fitted scores and pool them to fit a single CWTR.

\begin{algorithm}[!htbp]
\spacingset{1}
\caption{Learning a CWTR by cross-fitting and weighted classification}
\label{alg:cross-fitted-cwtr}
\begin{algorithmic}[1]
\Require Cluster data $\{O_i\}_{i=1}^M$, value weight $w_q$, learner (IPW, AIPW, or ODRL), rule class $\calD_M$, and fold count $R$.
\Ensure Estimated CWTR $\widehat d$.
\State \textbf{Stage 1. Cross-fitting.} Partition whole clusters into folds $I_1,\ldots,I_R$.
\For{$r=1$ to $R$}
    \State Fit and tune nuisance models on $I_r^c$. Use known assignment probabilities in a CRT or estimate them in a COS.
    \State For each $i\in I_r$, compute $\widehat Z_{q,i}$ using $w_q(\bH_i)A_i\overline Y_i/\widehat p_{A_i,i}$ (IPW), \eqref{eq:aipw-score} (AIPW), or \eqref{eq:odrl-score} (ODRL).
\EndFor
\State \textbf{Stage 2. Weighted classification.} Pool the scores and minimize the average loss in \eqref{eq:direct-loss} over $\calD_M$ to obtain $\widehat d$.
\end{algorithmic}
\end{algorithm}

\section[Fisher consistency, double robustness, and score variability]{Fisher consistency, double robustness,\\and score variability}\label{sec:population}\label{sec:score-bridge}

We study how the AIPW and ODRL cluster scores guide rule learning. First, we establish when their population criteria share an optimal CWTR. Second, we examine how treatment and outcome model errors affect rule comparisons. Third, we determine when outcome adjustment reduces score variability in CRTs. The following theorem characterizes excess risk and establishes Fisher consistency and double robustness.

\begin{theorem}[Fisher consistency, double robustness, and Neyman orthogonality]\label{thm:population-learning}
For each learner $\kappa\in\{\mE,\mR\}$, let $L_q^\kappa$ denote its classification risk at the true nuisance functions. Under Assumptions~\ref{assump:superpopulation}--\ref{assump:causal}, every measurable CWTR $d$ with finite risk satisfies $L_q^\kappa(d)-L_q^\kappa(d^*)=\bbE\!\left[c_\kappa w_q|\overline\tau|\ind\{d(\bH)\ne d^*(\bH)\}\right]$, where $c_{\mE}=1$ and $c_{\mR}=2\pi(1-\pi)$. Thus $d^*$ minimizes both risks. If the treatment model is correct or the outcome regressions are correct, each learner recovers the true risk difference between any two rules. The first-order derivative of this difference with respect to the nuisance functions vanishes at the truth.
\end{theorem}

Several remarks are in order. First, AIPW weights each incorrect decision by the benefit forgone and the value weight. ODRL further downweights errors where one treatment is rare. Second, the two population criteria rank rules identically under a constant assignment probability but can favor different rules in a restricted class when overlap varies. Third, both methods can learn an optimal CWTR when either treatment assignment or outcomes are modeled correctly, and the bias in rule comparisons is bounded by products of the corresponding estimation errors (see Supplementary Theorems~\suppref{S2} and~\suppref{S3}). In a CRT, using the known assignment probabilities eliminates nuisance bias in rule comparisons, while outcome adjustment can still affect score variability. Proposition~\ref{prop:score-bridge} compares the three learners' scores under a constant assignment probability.

\begin{proposition}[Score comparison in a CRT]\label{prop:score-bridge}\label{prop:balanced-equivalence}
Suppose the assignment probability is constant and known, $\pi=\pi_0\in(0,1)$. Conditional on the outcome fits from independent training clusters, we have $Z_q^{\mR}(e_0,b)=2\pi_0(1-\pi_0)Z_q^{\mE}(\pi_0,\mu_1,\mu_{-1})$, where $b=(1-\pi_0)\mu_1+\pi_0\mu_{-1}$. At profiles with $w_q>0$, AIPW has lower conditional score variance than IPW exactly when $|b-b_0|<|b_0|$, where $b_0$ uses the true arm-specific conditional outcome means.
\end{proposition}

Three insights follow from Proposition~\ref{prop:score-bridge}. First, over a common rule class, compatible outcome fits give AIPW and ODRL the same empirical minimizers. Incompatible fits can yield different rules. Second, either learner can have lower conditional score variance. For example, ODRL can have lower variance than AIPW when the treatment probability $\pi_0$ is small, even with correct outcome regressions. Third, at profiles with $w_q>0$, AIPW has lower conditional score variance than IPW when the two arm-specific outcome regressions together give a sufficiently accurate estimate of $b_0$ (see Supplementary Section~\suppref{S5.5.3}).

\section[Value regret under direct optimization and surrogate learning]{Value regret under direct optimization\\and surrogate learning}\label{sec:binary-sieves}\label{sec:surrogate}

Surrogate learning uses a tractable loss to fit a score to weighted cluster labels, allowing models such as kernel support vector machines and neural networks to learn nonlinear rules that assign treatment by the sign of the score. We study the loss in value when a rule is fitted by minimizing the empirical weighted classification loss or a computationally simpler surrogate loss. Theorem~\ref{thm:main-direct-regret} bounds value regret under direct optimization in terms of approximation, nuisance estimation, sampling, and optimization errors.

\begin{theorem}[Regret under direct optimization]\label{thm:main-direct-regret}
Given the nuisance fits and a rule class of Vapnik--Chervonenkis dimension $v$, let $\widehat d$ minimize the empirical AIPW or ODRL classification loss within tolerance $\rho_M$ on $n$ independent learning clusters. Under the conditions of Supplementary Theorem~\suppref{S4}, for each $0<\delta<1$ the following bound holds with conditional probability at least $1-\delta$,
\[
\nu_q\underline c_\kappa\{V_q(d^*)-V_q(\widehat d)\}
\leq a_{\kappa,q}+b_{\kappa,q}+\rho_M+C_\delta K_{\kappa,q}\sqrt{(v\vee1)/n},
\]
where $a_{\kappa,q}$ is the infimum of the excess classification risk in the rule class, $b_{\kappa,q}$ bounds the contribution of products of treatment and outcome regression errors, and $K_{\kappa,q}$ bounds the absolute fitted score $|\widehat Z_q^\kappa|$. The overlap factor $\underline c_\kappa$ is $1$ for AIPW and $2\epsilon_M(1-\epsilon_M)$ for ODRL, and $C_\delta$ depends only on $\delta$.
\end{theorem}

Four implications follow. First, nuisance bias is second order in COSs and vanishes in CRTs when the known assignment probabilities are used, though outcome adjustment can still reduce score variability as shown in Section~\ref{sec:score-bridge}. Second, richer rule classes can reduce approximation error at the cost of a larger sampling term. Third, moving away from equal allocation increases the leading term in each learner's regret bound by the same factor. Finally, pooling a fixed number of comparably sized folds preserves the $M^{-1/2}$ sampling rate. Faster rates are possible under a margin condition. See Supplementary Proposition~\suppref{S2}, Corollaries~\suppref{S1} and~\suppref{S2}, and Theorem~\suppref{S5} for details.

For surrogate learning, Theorem~\ref{thm:main-hinge-regret} shows when nuisance bias remains of product order and bounds value regret for hinge loss with scores in $[-1,1]$.

\begin{theorem}[Robustness under surrogate learning]\label{thm:main-hinge-regret}
Suppose $\phi$ is a calibrated margin loss and $\phi(u)+\phi(-u)$ is constant over the allowed score range. Under the conditions of Supplementary Theorem~\suppref{S6}, replacing the true nuisance functions by their estimates changes the population risk difference between any two candidate scores by at most a constant times $b_{\kappa,q}$. In particular, if $\widehat g$ minimizes empirical hinge risk within $\rho_M$ over scores taking values in $I=[-1,1]$, then
\[
\nu_q\underline c_\kappa\{V_q(d^*)-V_q(\sgn\widehat g)\}
\le A_{\phi,I}+2\Delta_{\phi,b}+\rho_M+2b_{\kappa,q},
\]
where $A_{\phi,I}$ is the approximation error in population hinge risk relative to all measurable scores in $I$, and $\Delta_{\phi,b}$ is the largest absolute difference between the sample and population averages of $\widehat Z_q^\kappa g$ over candidate scores $g$.
\end{theorem}

Two implications follow. First, for hinge loss on $[-1,1]$, cancellation limits the nuisance term in the value regret bound to products of treatment and outcome estimation errors. Second, without cancellation, as with logistic loss, a first-order nuisance term can enter the surrogate risk bound used to control value regret. See Supplementary Section~\suppref{S4.4} for details.

\section{Simulation studies}\label{sec:simulations}

We evaluate CWTR learning under four data-generating processes (DGPs) that vary nuisance complexity, the optimal decision boundary, and heterogeneity of member treatment effects. DGP~1 combines correctly specified linear nuisance models, a linear decision boundary, and homogeneous member effects. DGPs 2 and 3 retain this homogeneity but have nonlinear nuisance functions and nonlinear decision boundaries, given by a smooth circle and a decision tree, respectively. DGP~4 adds opposing member effects while retaining nonlinear nuisance functions and a nonlinear decision boundary. In particular, parametric models are used to estimate the linear nuisance functions in DGP~1, and a factorial analysis assesses robustness to nuisance misspecification by omitting a confounder from the propensity model, the outcome models, or both. For each DGP, we generate $M\in\{20,50,100,200\}$ independent clusters with between 40 and 60 members under observational assignment or Bernoulli randomization with $\pi_1=\pi_{-1}=0.5$. Cluster size is informative in every DGP through the prognostic term $0.75(N-50)/10$ and also affects the distribution of treatment effect modifiers in DGPs~1--3. The intracluster correlation coefficient is set to be $0.10$.

We compare the three direct learners, IPW, AIPW, and ODRL, with the clustered Q-learning estimator of \citet{song2026csmart}. All direct learners use ten-fold cluster cross-fitting, with parametric nuisance models in DGP~1 and a Super Learner ensemble \citep{vanderlaan2007super} comprising \texttt{SL.mean}, \texttt{SL.glm}, \texttt{SL.glmnet}, \texttt{SL.earth}, and \texttt{SL.ranger} in \mbox{DGPs~2--4}. Within each DGP, they share the same CWTR class and fitting procedure. We directly minimize the empirical weighted classification loss over linear decision rules in DGP~1 and decision trees of depth at most two in DGPs~3 and 4. In DGP~2, we minimize a bounded hinge surrogate loss over Gaussian RKHS scores. Clustered Q-learning retains its original mixed model specification, with a linear treatment contrast shared across members. In the primary analysis, the direct learners target the cluster-average value $V_C$. We also fit each direct learner to target the individual-average value $V_I$, while retaining the same nuisance predictions and tuning folds. Across 500 replications per setting, we evaluate both sets of fitted CWTRs using the population regret $V_q(d^\ast)-V_q(\widehat d)$ for $q\in\{C,I\}$ and the misclassification rate, and quantify treatment disagreement between the rules fitted to the cluster-average and individual-average value targets. We report means and corresponding $95\%$ Monte Carlo intervals. Supplementary Section~\suppref{S6} includes the full details of the simulation design.

\begin{figure}[!htbp]
\spacingset{1}
\centering
\includegraphics[width=\textwidth]{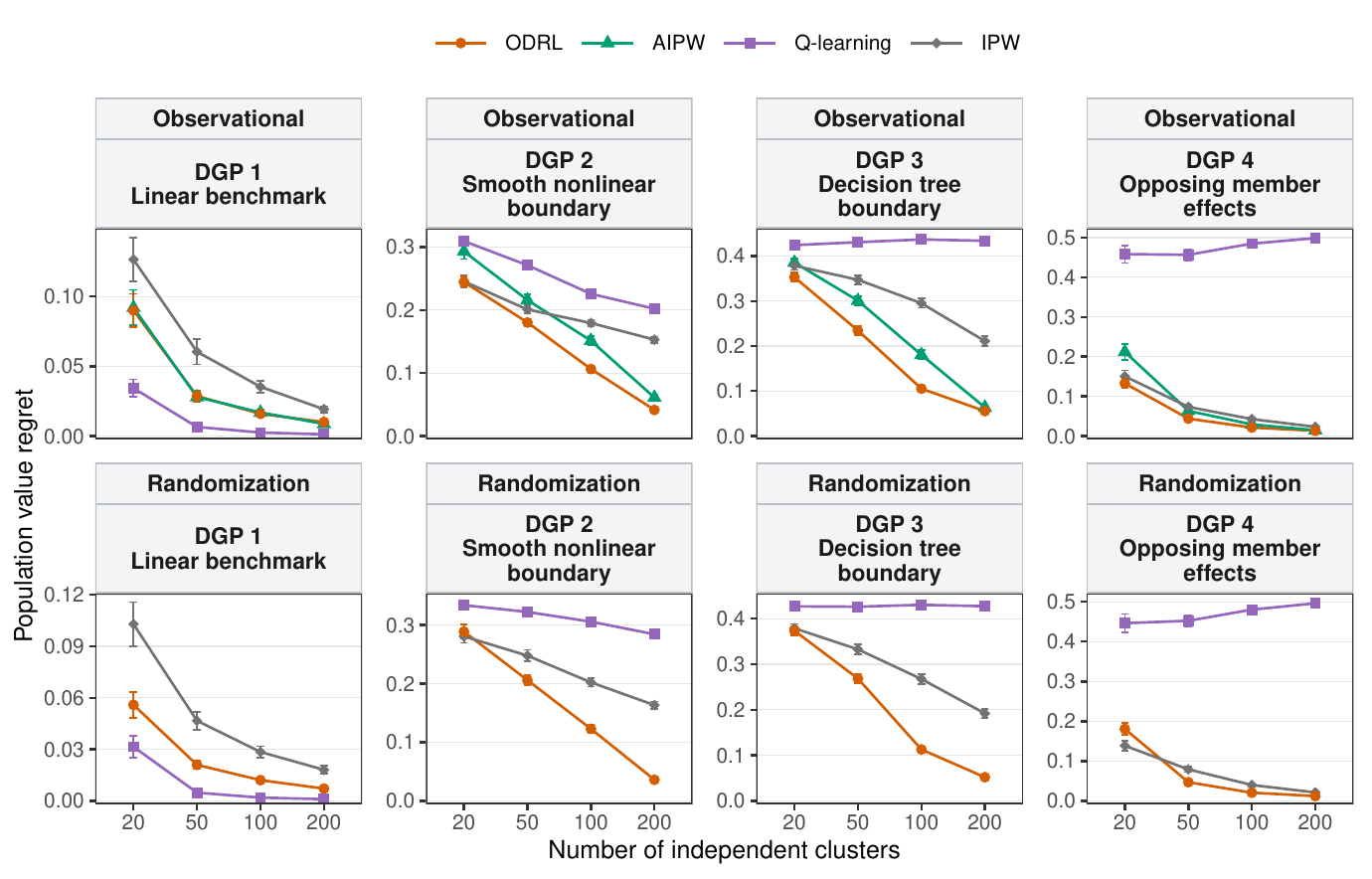}
\caption{\small Cluster-average regret under observational assignment and randomization. Points and bars show means and pointwise $95\%$ Monte Carlo intervals over 500 replications. DGP~1 uses correct parametric nuisance specifications. AIPW and ODRL coincide under the compatible outcome regression fits used in the randomized simulations. Vertical scales vary, and lower regret is better.}
\label{fig:simulation-methods}
\end{figure}

First, in DGP~1, where the linear mixed model was correctly specified, Q-learning achieved the lowest mean cluster-average regret and misclassification rate in all eight settings, as shown in Figure~\ref{fig:simulation-methods} and Supplementary Figure~\suppref{S1}, respectively. The direct learners improved as the number of clusters increased. At $M=200$, ODRL's excess mean regret relative to Q was $0.0088$ under observational assignment and $0.0061$ under randomization. In this setting, direct learning trades some estimation accuracy for greater modeling flexibility, consistent with the advantage that \citet{mo2022efficient} found for indirect learning under correct model specification with independent individual-level data.

Second, the comparison reverses when the optimal CWTR has a nonlinear decision boundary. Across all 24 settings in DGPs 2--4, ODRL reduced paired mean regret by $12.5\%$ to $97.6\%$ relative to Q-learning. For example, at $M=200$ under observational assignment, ODRL and Q-learning had mean regrets of $0.0415$ and $0.2021$ in DGP~2, and $0.0554$ and $0.4340$ in DGP~3. CWTRs based on Gaussian RKHS scores and decision trees accommodate the circular and quadrant decision boundaries, respectively, whereas the linear Q-learning contrast model cannot represent either nonlinear boundary. This advantage is most pronounced in DGP~4, which combines opposing member effects with a nonlinear decision boundary. Moreover, in DGPs 3 and 4, Q's mean regret was higher at $M=200$ than at $M=20$ under both assignment mechanisms, whereas the direct learners improved with more clusters.

Third, holding the CWTR class fixed reveals differences among the direct learners. IPW generally had higher mean regret than the orthogonal learners, AIPW and ODRL, particularly with more clusters. Under observational assignment, ODRL achieved lower mean regret than AIPW in all 12 nonlinear settings. Under balanced Bernoulli randomization, AIPW and ODRL yielded identical CWTRs with compatible outcome regressions.

Fourth, the DGP~1 factorial nuisance misspecification experiment highlights the sensitivity of IPW and Q-learning to propensity score and outcome model misspecification, respectively, and the double robustness of AIPW and ODRL (Supplementary Figure~\suppref{S2}). Omitting the confounder from the propensity score model renders IPW inconsistent, whereas omitting it from the outcome model renders Q-learning inconsistent. The orthogonal learners maintain low regret when either nuisance component is correctly specified, but not necessarily both.

\begin{table}[!htbp]
\spacingset{1}
\centering
\caption{\small Treatment disagreement between CWTRs fitted for cluster-average and individual-average value. Entries are mean disagreement percentages (\%) with Monte Carlo standard errors in parentheses. AIPW and ODRL coincide under the compatible outcome regression fits used in the randomized simulations. }
\label{tab:simulation-target-disagreement}
\fontsize{10}{11.5}\selectfont
\setlength{\tabcolsep}{3pt}
\renewcommand{\arraystretch}{1.02}
\begin{tabular*}{\textwidth}{@{\extracolsep{\fill}}crrrrrr@{}}
\toprule
& & \multicolumn{3}{c}{Observational} & \multicolumn{2}{c}{Randomization} \\
\cmidrule(lr){3-5}\cmidrule(l){6-7}
DGP & $M$ & ODRL & AIPW & IPW & ODRL/AIPW & IPW \\
\midrule
\multirow{4}{*}{1} & 20 & 1.61 (0.38) & 2.13 (0.44) & 2.48 (0.49) & 1.26 (0.26) & 1.59 (0.34) \\
 & 50 & 1.15 (0.22) & 0.89 (0.19) & 2.21 (0.40) & 0.86 (0.19) & 1.42 (0.26) \\
 & 100 & 1.10 (0.19) & 0.80 (0.15) & 2.37 (0.37) & 0.73 (0.13) & 1.50 (0.23) \\
 & 200 & 0.81 (0.13) & 0.65 (0.12) & 1.03 (0.16) & 0.80 (0.13) & 1.15 (0.19) \\
\addlinespace[3pt]
\multirow{4}{*}{2} & 20 & 3.37 (0.57) & 4.23 (0.66) & 3.21 (0.52) & 4.96 (0.65) & 5.62 (0.76) \\
 & 50 & 4.14 (0.49) & 5.03 (0.66) & 2.99 (0.39) & 5.10 (0.50) & 6.69 (0.71) \\
 & 100 & 3.66 (0.30) & 5.27 (0.51) & 4.68 (0.48) & 5.95 (0.50) & 6.43 (0.63) \\
 & 200 & 3.10 (0.20) & 3.56 (0.27) & 3.73 (0.33) & 3.23 (0.19) & 6.28 (0.52) \\
\addlinespace[3pt]
\multirow{4}{*}{3} & 20 & 2.87 (0.43) & 2.99 (0.43) & 2.38 (0.39) & 3.42 (0.44) & 4.58 (0.51) \\
 & 50 & 4.57 (0.48) & 3.56 (0.41) & 5.24 (0.53) & 5.20 (0.49) & 5.87 (0.53) \\
 & 100 & 1.96 (0.26) & 3.47 (0.38) & 5.01 (0.49) & 1.81 (0.25) & 5.83 (0.54) \\
 & 200 & 0.71 (0.11) & 0.94 (0.16) & 3.97 (0.39) & 0.71 (0.11) & 4.07 (0.42) \\
\addlinespace[3pt]
\multirow{4}{*}{4} & 20 & 0.83 (0.19) & 0.98 (0.21) & 1.12 (0.22) & 0.97 (0.21) & 1.29 (0.26) \\
 & 50 & 0.47 (0.11) & 0.71 (0.15) & 0.93 (0.16) & 0.57 (0.12) & 0.69 (0.14) \\
 & 100 & 0.08 (0.03) & 0.37 (0.09) & 0.40 (0.08) & 0.12 (0.04) & 0.65 (0.12) \\
 & 200 & 0.08 (0.02) & 0.10 (0.03) & 0.14 (0.04) & 0.08 (0.02) & 0.25 (0.06) \\
\bottomrule
\end{tabular*}
\end{table}

Finally, CWTRs fitted separately for cluster-average and individual-average value yielded similar treatment decisions. Mean disagreement ranged from $0.08\%$ to $6.69\%$ across methods and settings (Table~\ref{tab:simulation-target-disagreement}). The orthogonal learners generally had lower disagreement than IPW, particularly at a larger number of clusters. For ODRL at $M=200$, mean disagreement was below $1\%$ in DGPs~1, 3, and 4 and between $3.10\%$ and $3.23\%$ in DGP~2 across the two assignment mechanisms. For these ODRL fits, changing the fitting value target altered mean regret by less than $0.0019$ under either evaluation target (Supplementary Figure~\suppref{S3}). These findings illustrate the practical relevance of Theorem~\ref{prop:value-identification}, which establishes that both value targets share the same unrestricted population optimizer.

\section{Application to educational information in Mexico}\label{sec:application}

We use the Mexican school information experiment of \citet{Avitabile2018} to examine how baseline school characteristics can guide program allocation to increase subsequent examination participation. Control students completed a baseline computer questionnaire; treatment students additionally received information about earnings at different education levels, life expectancy, and higher education scholarships. Assignment was by school. The analysis includes 3,498 students from 54 high schools, with 26 schools assigned to treatment and 28 to control. The outcome is recorded participation in the 2012 final-year ENLACE examination, coded as one for a recorded appearance and zero otherwise.

Each rule assigns a common treatment to a school, whose mean outcome summarizes participation among its analyzed students. Cohort sizes range from 25 to 105, motivating two ways to evaluate allocations. Cluster-average value $V_C$ weights schools equally, whereas individual-average value $V_I$ weights school means by cohort size so that students contribute equally. We compare both estimated value and agreement between rules fitted separately for these value targets.

Baseline predictors comprise cohort size, the fraction of girls, school means of age, lower-secondary grade point average (GPA), household income category, and earnings-belief error relative to the study benchmarks, observation fractions for income and earnings beliefs, and two region indicators. Schools were randomized within the North, Center, and South regions. We use their treatment fractions, $1/2$, $1/2$, and $3/7$, respectively, as the known conditional assignment probabilities. We fit IPW, AIPW, and ODRL rules using linear, decision tree, Gaussian kernel SVM, and neural network classes. Trees have maximum depth three. Nuisance outcome regressions use five-fold cross-fitting with Super Learner \citep{vanderlaan2007super}. The comparator, clustered Q-learning \citep{song2026csmart}, uses a linear mixed outcome model with treatment interactions. An additional five-fold outer cross-fitting procedure evaluates all learners on held-out schools using the same doubly robust AIPW value estimator. Section~\suppref{S7} of the Supplementary Material provides implementation details.

\begin{figure}[!htbp]
\spacingset{1}
\centering
\includegraphics[width=\textwidth]{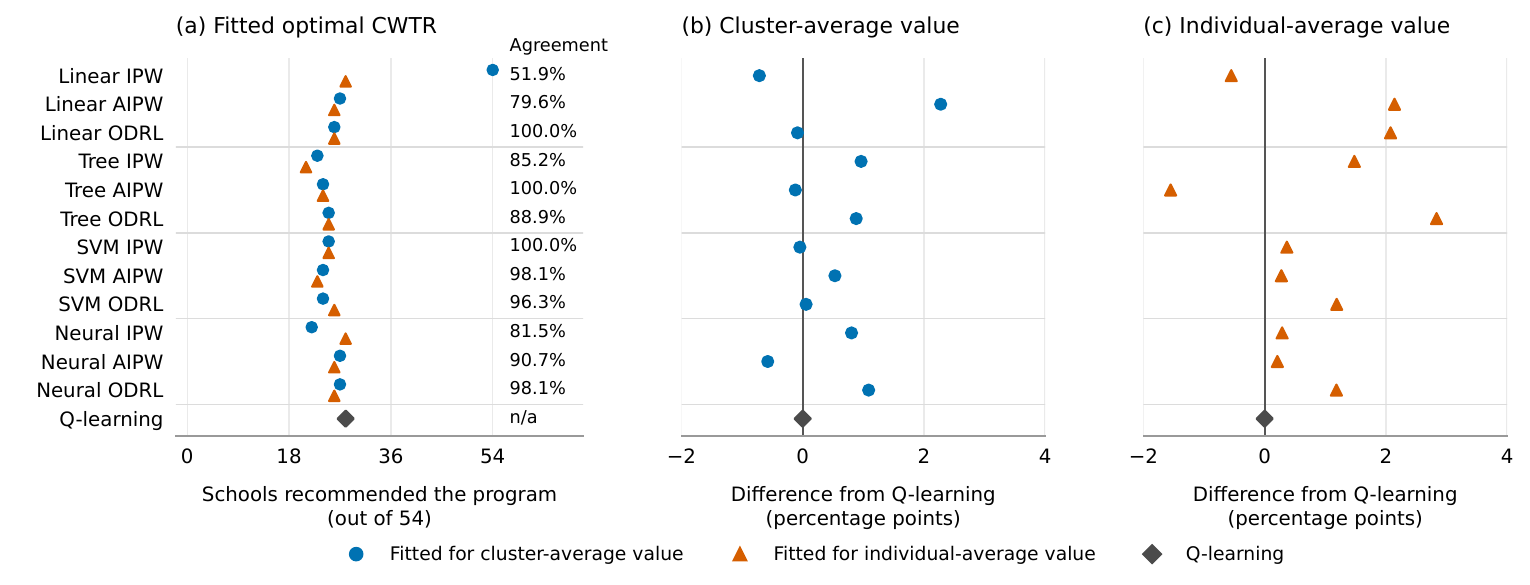}
\caption{\small School recommendations and held-out value differences from Q-learning. Panel~(a) shows selection counts and agreement between rules fitted for the two value targets using all 54 schools. Panels~(b) and~(c) show differences in AIPW value estimates from five-fold outer cross-fitting, in percentage points. Q-learning values are 60.21\% for the cluster-average target and 61.64\% for the individual-average target.}
\label{fig:mexico-policy}
\end{figure}

Figure~\ref{fig:mexico-policy} compares the final recommendations using all 54 schools and held-out post-learning value estimates. Q-learning provides the reference within each target, with cluster-average and individual-average values of 60.21\% and 61.64\%, respectively. First, seven of the twelve direct learners had higher held-out value estimates than Q-learning when schools received equal weight, and ten when students received equal weight. Linear AIPW gave the largest cluster-average gain (2.28 percentage points, to 62.49\%). Tree ODRL gave the largest individual-average gain (2.84 percentage points, to 64.48\%), equivalent to about three additional students with recorded examination participation per 100 students.

Second, linear learners can yield higher estimated values than Q-learning, as illustrated by linear AIPW under both targets. This finding highlights the distinction between outcome modeling and rule complexity. Q-learning derives recommendations from a linear mixed outcome model, whereas linear AIPW combines flexible outcome estimation with a linear decision rule. Flexible outcome modeling therefore allows nonlinear relationships between school characteristics and examination participation to inform a simple allocation rule.

Third, school recommendations generally agree closely across the two value targets. Full-sample agreement exceeds 85\% for nine of the twelve learners and ranges from 88.9\% to 100\% across the ODRL rule classes. Thus, most schools receive the same recommendation whether schools or students receive equal weight. This pattern is consistent with Theorem~\ref{prop:value-identification}, which establishes that the two value targets share the same optimal CWTR. Differences among fitted rules may arise from how well each rule class asymptotically approximates the true decision boundary and from finite-sample estimation error.

\begin{figure}[!htbp]
\spacingset{1}
\centering
\includegraphics[width=\textwidth]{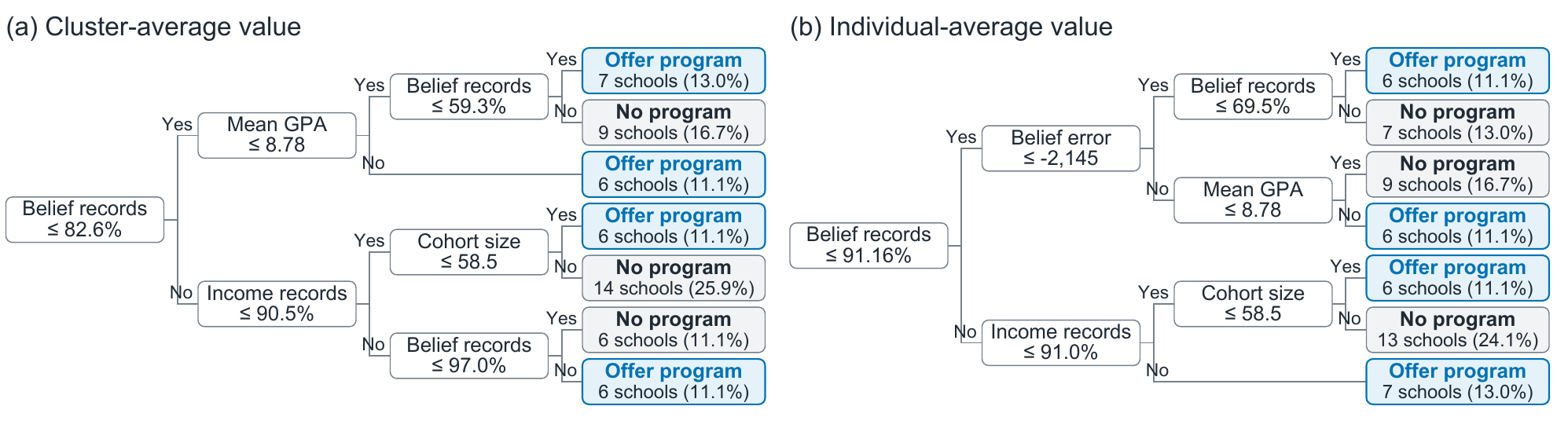}
\caption{\small Full-sample fitted ODRL trees. Leaves show school counts (percentages of all 54 schools). Belief and income records denote student response percentages. Belief error is the mean difference between perceived earnings and sex-specific benchmarks for high-school graduates. GPA is mean lower-secondary grade; cohort size counts analyzed students. }
\label{fig:mexico-odrl-trees}
\end{figure}

Finally, the ODRL trees connect school allocation to earnings expectations and academic preparation, as shown in Figure~\ref{fig:mexico-odrl-trees}. Both first split on the fraction of students with recorded earnings beliefs, then use prior GPA, cohort size, and income reporting. The individual-average tree also uses mean earnings-belief error. Among schools with belief reporting at most 91.16\% and mean belief error above approximately $-2{,}145$ pesos per month, it recommends the program when mean GPA exceeds 8.78. A plausible economic interpretation is that information and academic preparation are complementary. Information about educational returns and scholarships may be more actionable for students whose prior achievement places further education within reach. This interpretation accords with the finding of \citet{Avitabile2018} that students with stronger initial academic skills were better able to translate increased effort into learning gains.

\section{Concluding remarks}\label{sec:conclusion}
Cluster-level treatment assignment is often dictated by logistical, administrative, or intervention-specific constraints and must be treated as a fixed feature of the design. The resulting decision problem is to maximize population benefit through a common treatment while balancing potentially opposing effects among cluster members. We develop a nonparametric framework for this problem that accommodates informative cluster size and arbitrary within-cluster dependence without imposing homogeneity or parametric restrictions on treatment effects. We show that all nonnegative baseline value weights share an unrestricted optimal CWTR, determined by the sign of the cluster-average conditional treatment effect. Building on this characterization, we propose an IPW learner and two orthogonal learners based on AIPW and double residualization; the latter avoids inverse propensity weighting. Nonasymptotic regret bounds characterize their statistical and computational guarantees, while simulations and the data application demonstrate their potential to improve allocation relative to existing clustered Q-learning.

In practice, choosing a rule class involves balancing interpretability and flexibility. Linear rules and shallow trees offer interpretable options, whereas kernel SVMs or neural networks allow more flexible decision boundaries. Value weights should reflect the target population when evaluating a CWTR. Although \(d^\ast\) is optimal under all nonnegative weights, fitted rules within a restricted class may vary with the weights. Refitting across weights can therefore help assess the sensitivity of the resulting allocation. Finally, an important extension concerns multilevel factorial designs, in which distinct intervention components are assigned at the cluster and individual levels \citep{tong2026addressing}. Such settings motivate coordinated treatment rules that retain a common decision for the cluster-level component while tailoring the individual-level component to its members. Developing optimal rules requires jointly optimizing decisions at both levels, accounting for interactions between intervention components and aggregating member benefits into a population value. Extending our orthogonal learners to this setting is a promising direction for future research.

\clearpage
\setlength{\bibsep}{4pt plus 1pt minus 1pt}
\renewcommand{\bibfont}{\interlinepenalty=10000}
\bibliographystyle{chicago}
\bibliography{bibliography}

@article{athey2021policy,
  author  = {Athey, Susan and Wager, Stefan},
  title   = {Policy Learning with Observational Data},
  journal = {Econometrica},
  year    = {2021},
  volume  = {89},
  number  = {1},
  pages   = {133--161},
  doi     = {10.3982/ECTA15732}
}

@article{dml,
  author  = {Chernozhukov, Victor and Chetverikov, Denis and Demirer, Mert and Duflo, Esther and Hansen, Christian and Newey, Whitney and Robins, James},
  title   = {Double/Debiased Machine Learning for Treatment and Structural Parameters},
  journal = {The Econometrics Journal},
  year    = {2018},
  volume  = {21},
  number  = {1},
  pages   = {C1--C68},
  doi     = {10.1111/ectj.12097}
}

@article{kahan2023estimands,
  author  = {Kahan, Brennan C. and Li, Fan and Copas, Andrew J. and Harhay, Michael O.},
  title   = {Estimands in Cluster-Randomized Trials: Choosing Analyses That Answer the Right Question},
  journal = {International Journal of Epidemiology},
  year    = {2023},
  volume  = {52},
  number  = {1},
  pages   = {107--118},
  doi     = {10.1093/ije/dyac131}
}

@article{kitagawa2018should,
  author  = {Kitagawa, Toru and Tetenov, Aleksey},
  title   = {Who Should Be Treated? {Empirical} Welfare Maximization Methods for Treatment Choice},
  journal = {Econometrica},
  year    = {2018},
  volume  = {86},
  number  = {2},
  pages   = {591--616}
}

@article{li2025model,
  author  = {Li, Fan and Tong, Jiaqi and Fang, Xi and Cheng, Chao and Kahan, Brennan C. and Wang, Bingkai},
  title   = {Model-Robust Standardization in Cluster-Randomized Trials},
  journal = {Statistics in Medicine},
  year    = {2025},
  volume  = {44},
  number  = {20--22},
  pages   = {e70270},
  doi     = {10.1002/sim.70270}
}

@article{li2018balancing,
  title={Balancing covariates via propensity score weighting},
  author={Li, Fan and Morgan, Kari Lock and Zaslavsky, Alan M},
  journal={Journal of the American Statistical Association},
  volume={113},
  number={521},
  pages={390--400},
  year={2018},
  publisher={Taylor \& Francis}
}

@article{tong2026addressing,
  title={Addressing Cluster-Level Treatment Effect Heterogeneity in Sample Size Determination for Hierarchical 2$\times$ 2 Factorial Designs},
  author={Tong, Jiaqi and Li, Fan and Tong, Guangyu},
  journal={Biometrical Journal},
  volume={68},
  number={3},
  pages={e70146},
  year={2026},
  publisher={Wiley Online Library}
}

@misc{li2026clusterCATE,
  author = {Li, Changjun and Fang, Xi and Harhay, Michael O. and Forbes, Andrew B. and Wilson, F. Perry and Tong, Guangyu and Li, Fan},
  title  = {Leveraging Machine Learning to Estimate Individualized Treatment Effects in Cluster-Randomized Trials},
  year   = {2026},
  note   = {arXiv:2604.13406}
}

@article{qian2011performance,
  author  = {Qian, Min and Murphy, Susan A.},
  title   = {Performance Guarantees for Individualized Treatment Rules},
  journal = {The Annals of Statistics},
  year    = {2011},
  volume  = {39},
  number  = {2},
  pages   = {1180--1210},
  doi     = {10.1214/10-AOS864}
}

@article{robinson1988root,
  author  = {Robinson, Peter M.},
  title   = {Root-{N}-Consistent Semiparametric Regression},
  journal = {Econometrica},
  year    = {1988},
  volume  = {56},
  number  = {4},
  pages   = {931--954},
  doi     = {10.2307/1912705}
}

@article{song2026csmart,
  author  = {Song, Yao and Speth, Kelly and Kilbourne, Amy and Quanbeck, Andrew and Almirall, Daniel and Wang, Lu},
  title   = {{$Q$}-Learning with Clustered-{SMART} ({cSMART}) Data: Examining Moderators in the Construction of Clustered Adaptive Interventions},
  journal = {Biometrics},
  year    = {2026},
  volume  = {82},
  number  = {2},
  pages   = {ujag078},
  doi     = {10.1093/biomtc/ujag078}
}

@article{wang2024modelrobust,
  author  = {Wang, Bingkai and Park, Chan and Small, Dylan S. and Li, Fan},
  title   = {Model-Robust and Efficient Covariate Adjustment for Cluster-Randomized Experiments},
  journal = {Journal of the American Statistical Association},
  year    = {2024},
  volume  = {119},
  number  = {548},
  pages   = {2959--2971},
  doi     = {10.1080/01621459.2023.2289693}
}

@misc{zhangimai2023clustered,
  author = {Zhang, Yi and Imai, Kosuke},
  title  = {Individualized Policy Evaluation and Learning under Clustered Network Interference},
  year   = {2023},
  note   = {arXiv:2311.02467}
}

@article{zhao2012estimating,
  author  = {Zhao, Ying-Qi and Zeng, Donglin and Rush, A. John and Kosorok, Michael R.},
  title   = {Estimating Individualized Treatment Rules Using Outcome Weighted Learning},
  journal = {Journal of the American Statistical Association},
  year    = {2012},
  volume  = {107},
  number  = {499},
  pages   = {1106--1118},
  doi     = {10.1080/01621459.2012.695674}
}

@article{zhao2019efficient,
  author  = {Zhao, Ying-Qi and Laber, Eric B. and Ning, Yang and Saha, Sumona and Sands, Bruce E.},
  title   = {Efficient Augmentation and Relaxation Learning for Individualized Treatment Rules Using Observational Data},
  journal = {Journal of Machine Learning Research},
  year    = {2019},
  volume  = {20},
  number  = {48},
  pages   = {1--23}
}

@article{zhou2017residual,
  author  = {Zhou, Xin and Mayer-Hamblett, Nicole and Khan, Umer and Kosorok, Michael R.},
  title   = {Residual Weighted Learning for Estimating Individualized Treatment Rules},
  journal = {Journal of the American Statistical Association},
  year    = {2017},
  volume  = {112},
  number  = {517},
  pages   = {169--187},
  doi     = {10.1080/01621459.2015.1093947}
}

@article{zhou2023offline,
  author  = {Zhou, Zhengyuan and Athey, Susan and Wager, Stefan},
  title   = {Offline Multi-Action Policy Learning: Generalization and Optimization},
  journal = {Operations Research},
  year    = {2023},
  volume  = {71},
  number  = {1},
  pages   = {148--183},
  doi     = {10.1287/opre.2022.2271}
}

@article{keele2017optimal,
  author  = {Zubizarreta, Jos{\'e} R. and Keele, Luke J.},
  title   = {Optimal Multilevel Matching in Clustered Observational Studies: A Case Study of the Effectiveness of Private Schools under a Large-Scale Voucher System},
  journal = {Journal of the American Statistical Association},
  year    = {2017},
  volume  = {112},
  number  = {518},
  pages   = {547--560},
  doi     = {10.1080/01621459.2016.1240683}
}

@article{schulte2015q,
  title   = {{$Q$}- and {$A$}-Learning Methods for Estimating Optimal Dynamic Treatment Regimes},
  author  = {Schulte, Phillip J. and Tsiatis, Anastasios A. and Laber, Eric B. and Davidian, Marie},
  journal = {Statistical Science},
  volume  = {29},
  number  = {4},
  pages   = {640--661},
  year    = {2014},
  doi     = {10.1214/13-STS450}
}

@article{murphy2005generalization,
  title   = {A Generalization Error for {$Q$}-Learning},
  author  = {Murphy, Susan A.},
  journal = {Journal of Machine Learning Research},
  volume  = {6},
  number  = {37},
  pages   = {1073--1097},
  year    = {2005}
}

@article{mo2022efficient,
  title={Efficient learning of optimal individualized treatment rules for heteroscedastic or misspecified treatment-free effect models},
  author={Mo, Weibin and Liu, Yufeng},
  journal={Journal of the Royal Statistical Society: Series B (Statistical Methodology)},
  volume={84},
  number={2},
  pages={440--472},
  year={2022},
  publisher={Wiley Online Library}
}

@misc{tong2026orthogonal,
  author = {Tong, Jiaqi and Li, Fan},
  title = {Orthogonal double residual learning for optimal individualized treatment rules},
  year = {2026},
  note = {arXiv:2608.24085},
  url = {https://arxiv.org/abs/2608.24085}
}

@article{vanderlaan2007super,
  author  = {van der Laan, Mark J. and Polley, Eric C. and Hubbard, Alan E.},
  title   = {{Super Learner}},
  journal = {Statistical Applications in Genetics and Molecular Biology},
  year    = {2007},
  volume  = {6},
  number  = {1},
  pages   = {Article 25},
  doi     = {10.2202/1544-6115.1309}
}

@book{DonnerKlar2000,
  author    = {Donner, Allan and Klar, Neil},
  title     = {Design and Analysis of Cluster Randomization Trials in Health Research},
  publisher = {Arnold},
  address   = {London},
  year      = {2000}
}

@article{Avitabile2018,
  author  = {Avitabile, Ciro and de Hoyos, Rafael},
  title   = {The heterogeneous effect of information on student performance: Evidence from a randomized control trial in {Mexico}},
  journal = {Journal of Development Economics},
  year    = {2018},
  volume  = {135},
  pages   = {318--348},
  doi     = {10.1016/j.jdeveco.2018.07.008}
}

@article{austin2026using,
  title={Using Propensity Score Weighting With Clustered Data When the Treatment Is Applied at the Level of the Cluster and Outcomes Are Assessed at the Level of the Individual: The Observational Analog of Cluster Randomization Trials},
  author={Austin, Peter C},
  journal={Statistics in Medicine},
  volume={45},
  number={8-9},
  pages={e70501},
  year={2026},
  publisher={Wiley Online Library}
}
\end{document}